\documentclass{optica-article}
\journal{opticajournal}
\articletype{Research Article}
\usepackage{amsmath,bm,graphicx,placeins,float}
\usepackage{lineno}
\begin{document}
\title{Physics-guided inverse design of integrated photonic equalisers}

\author{Ruben Van Assche\authormark{1, 2}, Peter Bienstman\authormark{1, 2}}
\address{\authormark{1} Photonics Research Group, INTEC, Ghent University - imec, 9052 Ghent, Belgium.}
\address{\authormark{2} imec, Kapeldreef 75, 3001 Leuven, Belgium.}
\email{\authormark{*}ruben.vanassche@ugent.be}
\begin{abstract*}
In contrast to classical reservoir computing where a linear readout can be trained using a closed-form linear regression, designing integrated photonic equalisers conventionally requires repeated black-box optimisation of an optical readout, which is a time-intensive procedure, due to a photodiode removing all phase information, making it such that all solutions differing by only a constant phase result in the same intensity. To alleviate this, we introduce a task-specific analytical proxy diagnostic value that can rapidly characterise computational suitability through symbol-class contrast, accessibility of the target to quadratic combination of states, and compatibility with square-law detection. The resulting diagnostic is evaluated from optical-state statistics and closed-form regression, without iterative training of the physical readout. Across variations in transmission conditions, network size, excitation and propagation topology, architecture-level Spearman correlations between the diagnostic and equalisation performance range from 0.961 to 0.993. Exploiting the diagnostic for inverse design yields architectures that reduce mean-squared error by 33.5$\%$, bit-error ratio by a factor of 6.6 and optical loss by 17.3 dB relative to the unoptimised uniform-delay reference across ten unseen phase realisations. Analytical screening is 13–36 times faster than repeated readout optimisation. These results establish a physics-guided approach to designing integrated photonic equalisers using a closed form metric.
\end{abstract*}

\section*{Introduction}
\label{sec:introduction}

Fibre-optic communication systems increasingly require equalisation of chromatic dispersion, bandwidth limitations and nonlinear waveform distortion. Digital signal processing provides flexible compensation, but the complexity of electronic reception and signal processing motivates approaches that act directly on the optical waveform \cite{karanov2018endtoend}. Integrated photonics offers such a route: propagation, interference and wavelength-selective filtering implement high-bandwidth transformations before electronic conversion \cite{bogaerts2020programmable,shastri2021photonics}. This opportunity is particularly attractive for passive processors, although their overall efficiency also depends on optical loss, detection, tuning and amplification.

Photonic reservoir computing is one promising approach to temporal optical processing. A fixed but random dynamical network maps the input waveform onto a set of feature-rich states that retain information about its history; a task-specific readout in the form of a linear combination of these states is then trained to extract the desired output \cite{jaeger2004harnessing,tanaka2019recent}. Optical implementations range from delayed-feedback systems to passive interferometric networks, with recurrent propagation and coherent interference providing complementary temporal observations \cite{appeltant2011information,vinckier2015high}. Integrating the readout, i.e. taking the linear combination of states in the optical domain, is important for operation without high-bandwidth electronic processing of every reservoir state. This however means that the linear combination takes place before the nonlinearity of the photodiode, making it impossible to perform a simple linear regression as training, at least not when maintaining the phase degree of freedom before the photodiode.\cite{freiberger2019training,ma2023integrated}.

Recent optical-communications demonstrations illustrate both the potential and the architectural diversity of photonic equalisers. Spatially distributed reservoirs have been used for compensation of transmission impairments in coherent formats, while a recurrent reservoir with programmable optical readout has demonstrated real-time equalisation of fibre-induced distortion for amplitude modulation \cite{masaad2024fourport,vanassche2026realtime}. Feed-forward alternatives use optical tap delays and interferometric weights, including integrated time-delayed perceptrons and networks evaluated for dispersion and nonlinear-distortion compensation \cite{staffoli2023timedelay,staffoli2025multispan}. Resonator-based reservoirs and programmable temporal kernels provide other ways to shape the optical impulse response \cite{kuhl2025cascaded,liu2026temporal}. At high symbol rates, recurrent optical spectrum slicing and deep optical reservoir architectures have further demonstrated optical-domain preprocessing for dispersion-impaired signals \cite{sozos2022ross,liu2026ross,wang2026terabit}. These approaches differ not only in their internal dynamics, but also in whether information is extracted by a coherent optical combiner, one or several intensity detectors, or additional electronic processing. Their results therefore cannot be compared solely through reservoir size or nominal memory depth.

This progress creates a design problem that is less well understood than the operation of any individual architecture. Waveguide delays, coupling, input excitation and readout geometry determine which temporal features the network presents to its detector. Studies show that photonic inverse design and hardware-aware optimisation offer powerful methods for finding functional circuits \cite{molesky2018inverse,hughes2018training}, yet evaluating a candidate equaliser commonly still involves fitting its readout and measuring the resulting task error. For example, an integrated readout combines the reservoir output fields using tunable interferometers before square-law photodetection. Although the optical field combination is linear, the detected intensity $I(t)=|\mathbf{w}\mathbf{x}(t)|^2$, depends quadratically on the complex readout weights, and makes ridge regression impossible due to the end result being independent of the phase before the detector. Repeating this procedure over many geometries, phase realisations and timing offsets can dominate the computational cost of architectural exploration, since no analytical solution for the weights exist and they must be optimised iteratively.

A second difficulty is that the information contained in the optical states is not necessarily accessible to the chosen detector. Memory-capacity and information-processing-capacity measures provide useful descriptions of reservoir dynamics, but do not by themselves determine performance under a specified coherent measurement \cite{dambre2012information,inubushi2017tradeoff}. When complex fields are coherently combined and detected by a single photodiode, the measured intensity is a positive-semidefinite rank-one quadratic function of the states. The much larger family of unrestricted Hermitian quadratic observables is therefore not physically available through that readout. A diagnostic based solely on state diversity or unrestricted target reconstruction may consequently overestimate the computational usefulness of a photonic configuration.

Here we develop a task-specific score for integrated readouts, $S_3$, to characterise this distinction without iteratively training the physical readout. It combines normalised symbol-class contrast, accessibility of the desired target by means of quadratic state features, and the concentration of the fitted quadratic operator into a single mode to facilitate square-law detection. The calculation uses labelled optical-state statistics and closed-form regression; it is analytical in the sense of avoiding black-box constrained-readout fitting, not in the sense of requiring no task data. We examine its association with trained-readout mean-squared error across transmission conditions, recurrent architectures and a nonrecurrent tapped-delay line. We then use $S_3$ to guide the inverse design of optical delays and input weights, evaluate transfer across unseen phase realisations, and benchmark the computational cost against readout-based screening. Rather than claiming an exact prediction of error, the objective is a physically informed and efficient criterion for selecting coherent photonic equalisers.

\section{Physical model and computational constraints}
\label{sec:physical_framework}

\subsection{Passive optical dynamics and the equalisation task}
\label{subsec:optical_network}

\begin{figure}[!htbp]
  \centering
  \includegraphics[width=1.2\linewidth]{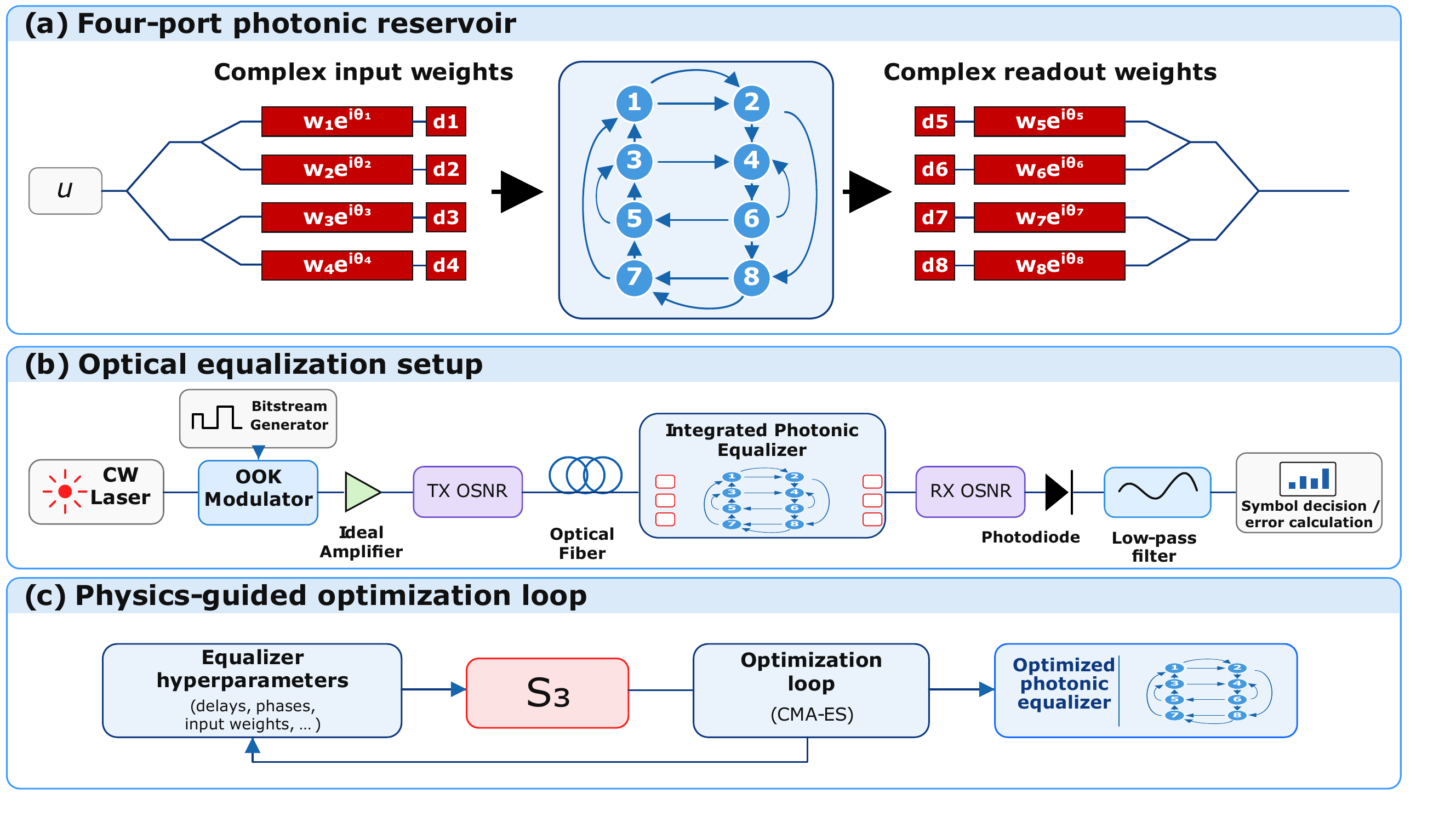}
  \caption{Photonic reservoir, simulation system and score-guided inverse design. \textbf{(a)} Four-port architecture with reconfigurable weights in input and readout layer. The delays $d_i$ of each input and output are hyperparameters of the system influencing performance. \textbf{(b)} On--off-keyed waveforms generated in VPIphotonics propagate through the fibre link before entering a silicon-nitride photonic equaliser modelled in PhotonTorch. Coherently combined fields with trainable weights undergo photodetection, electrical filtering and symbol-error evaluation. \textbf{(c)} Candidate optical delays, phases and input weights determine the field states used to compute $S_3$. CMA-ES iteratively updates these physical parameters without involving the optical readout at each evaluation. That readout is trained separately at the end to assess the finally selected architecture.}
  \label{fig:system_and_optimisation}
\end{figure}

We consider a passive, spatially distributed four-port photonic reservoir with input and readout weights \ref{fig:system_and_optimisation} (a)\cite{sackesyn2021nonlinear}. An incoming signal gets distributed over the input ports and multiplied by complex weights before being transmitted to the recurrent photonic network. Optical mixing nodes are interconnected by waveguides that introduce propagation delays, phase shifts and loss. Multiple recurrent optical paths carry the incident waveform through the network; their interference produces different mixtures of the current and preceding symbols at the readout ports. The network itself is passive, while the complex weights applied at the input and readout can be varied to control how its dynamics are excited and measured.

The simulated link and score-guided design workflow are illustrated in Fig.~\ref{fig:system_and_optimisation} (b-c).

Let $\bm{u}(t)$ collect the distorted fields after fiber propagation which are injected into the reservoir ports. We denote the complex fields accessible to the readout by $\bm{x}(t)\in\mathbb{C}^{N \times 1}$, with $N=8$ for the reference network; $N$ is varied in the reservoir-size comparison. In the linear-propagation regime, a fixed reservoir geometry $\bm{\theta}_{R}$ acts on the injected fields as
\begin{equation}
\bm{x}(t)=\int_{0}^{\infty}\bm{G}_{R}(\tau;\bm{\theta}_{R})\,\bm{u}(t-\tau)\,\mathrm{d}\tau,
\label{eq:reservoir_response}
\end{equation}
where $\bm{G}_{R}$ is the multiport impulse-response matrix, including coupling, propagation and recurrent interference. The purpose of the reservoir is to construct a set of temporally mixed optical representations from which the transmitted symbols can be recovered by a simple linear combination followed by photodetection.

The equalisation task associates the received waveform with a sequence of transmitted symbols $b_k$. Successful processing requires that the relevant distinctions between these symbols survive the optical transformation and can be recovered from the measured reservoir output. The distinction between information represented by the fields and information recoverable from the measurement is central to the design approach developed below.

\subsection{What a square-law readout can measure}
\label{subsec:physical_readout}

Consider one readout channel in which the complex reservoir fields are weighted and coherently combined before photodetection. Optical readout delays $d_j$ may be included by defining the fields arriving at the combiner as $\widetilde{x}_j(t)=x_j(t-d_j)$ and collecting them into a column vector $\widetilde{\bm{x}}(t)$. For complex-valued weights collected in a row vector $\bm{w}$, the combined field is $z(t)=\bm{w}\widetilde{\bm{x}}(t)$. Before accounting for the electrical response of the receiver, ideal square-law detection gives an intensity proportional to
\begin{equation}
\begin{aligned}
q(t)&=|z(t)|^{2}
=\left|\bm{w}\widetilde{\bm{x}}(t)\right|^{2}\\
&=\widetilde{\bm{x}}^{\dagger}(t)
\underbrace{\bm{w}^{\dagger}\bm{w}}_{\bm{H}_{\mathrm{phys}}}
\widetilde{\bm{x}}(t).
\end{aligned}
\label{eq:physical_quadratic}
\end{equation}
Thus, linear optical propagation and coherent interference, followed by photodetection, implement a quadratic transformation of the optical states. The nonlinear operation required for the mitigation of nonlinear effects thus occurs at the detector.\cite{vandoorne2014experimental,vinckier2015high}.

A general real-valued quadratic observable of the complex states can be expressed as
\begin{equation}
q_{\bm{H}}(t)=\widetilde{\bm{x}}^{\dagger}(t)\bm{H}\widetilde{\bm{x}}(t),
\qquad \bm{H}=\bm{H}^{\dagger}.
\label{eq:general_quadratic}
\end{equation}
By contrast, Eq.~\eqref{eq:physical_quadratic} restricts the kernel realised by a single coherent combiner and a single intensity detector to
\begin{equation}
\bm{H}_{\mathrm{phys}}=\bm{w}^{\dagger}\bm{w},\qquad
\operatorname{rank}(\bm{H}_{\mathrm{phys}})=1
\quad (\bm{w}\neq\bm{0}).
\label{eq:rank_one_kernel}
\end{equation}
This kernel is necessarily positive semidefinite. Even with freely adjustable complex weights, the optical readout therefore accesses only a subset of all quadratic observables. Practical constraints on optical weights can restrict that subset further.

For example, the two-state observable $|x_1|^{2}+|x_2|^{2}$ corresponds to the rank-two kernel $\bm{I}_2$. A single coherent projection instead gives
\begin{equation}
\left|w_1x_1+w_2x_2\right|^{2}
=|w_1|^2|x_1|^2+|w_2|^2|x_2|^2
+2\operatorname{Re}\!\left(w_1w_2^{*}x_1x_2^{*}\right),
\label{eq:interference_example}
\end{equation}
where an interference term appears whenever both fields contribute. Consequently, one coherent projection cannot reproduce $|x_1|^2+|x_2|^2$ for arbitrary complex states. It may nevertheless approximate that observable accurately on the restricted distribution of states generated by a particular task. The relevant limitation is therefore not rank alone, but the interaction between the readout constraint and the task-dependent state distribution. Multiple detector channels or subsequent electronic combinations would permit a broader class of observables. Note that our rank-one discussion concerns the specified single readout discussed here and is not a restriction on optical processing in general.

\subsection{From state representation to computational suitability}
\label{subsec:computational_suitability}

A reservoir may store substantial information about the input history, yet be poorly suited to a particular computation. Traditional reservoir diagnostics, such as memory capacity and information-processing capacity, characterise aspects of the information represented in its states \cite{dambre2012information,tanaka2019recent}; they do not, in general, specify how well a particular optical measurement can extract a task-dependent target. For the architecture considered here, three requirements will be distinguished: the reservoir must retain information relevant to the task; the target must be well represented by quadratic functions of the states; and the required quadratic transformation must be compatible with the rank-one form imposed by a weighted linear combination.

These requirements are influenced by different physical design variables. Internal delays and phases change the reservoir's temporal response and interference patterns, while input weights determine which dynamics are excited. Readout phases, amplitudes and delays alter the projection applied to the resulting states. A geometry with more pronounced recurrence or greater state diversity is not necessarily superior if the required information is presented in a form that the optical readout cannot extract. Conversely, a comparatively simple configuration may perform well when its state representation is aligned with the available measurement.

This motivates a task-dependent characterisation of the complete reservoir-readout system, rather than of the recurrence alone. In the next section, we formulate three complementary diagnostics and investigate whether their combination can predict task performance without needing to optimise the weights in the readout. We then investigate whether the diagnostic can serve as a useful objective (i.e. cost function) for inverse design of the physical architecture.

\section{Task-dependent analytical metric for photonic computation}
\label{sec:three_factor_metric}

We seek a diagnostic that separates three requirements: the optical fields must distinguish the symbols, represent the target through quadratic functions, and make that target compatible with a single coherent projection. Our construction combines established ideas from statistical discrimination, quadratic regression and low-rank approximation.

\subsection{Normalised bit-class contrast $\lambda_R$}
\label{subsec:lambda_R}

The first requirement is that the optical representation retains a measurable distinction between the two transmitted symbol classes. Separating classes using a data-dependent projection is a classical idea in statistical discrimination, while covariance-based spatial filtering similarly identifies projections with different class-conditional signal powers \cite{fisher1936multiple,koles1990spatial,blankertz2008optimizing}. Our construction is related to these methods but differs in its objective: we compare the second moments of complex optical fields under a square-law measurement, rather than maximising the conventional Fisher ratio of class-mean separation to within-class variance. 

\paragraph{Aligned optical samples and class-conditional second moments.}
For each reservoir configuration, the received optical waveform is propagated through the passive multiport network to obtain the complex field at each of the $N$ readout ports. We select symbol-centred samples with a specified temporal offset between the reservoir response and the transmitted sequence. For a fixed optical architecture and temporal alignment, consider the dataset
\begin{equation}
    \bigl\{(\bm{x}_k,b_k)\bigr\}_{k=1}^{M},
    \qquad \bm{x}_k\in\mathbb{C}^{N \times 1},\quad b_k\in\{0,1\}.
    \label{eq:app_contrast_samples}
\end{equation}
Here, $k$ indexes $M$ successive symbol-aligned observations. In particular, the $j$th component $x_{k,j}$ of the column vector
is the complex field at port $j$ at the sampling time associated with symbol
$k$. Thus, $\bm{x}_k$ contains the fields at \emph{all} readout ports for one
symbol, while averages over $k$ are temporal averages over
symbol observations. \\
Let $\mathcal{K}_c=\{k:b_k=c\}$, $M_c=|\mathcal{K}_c|$, and
$p_c=M_c/M$, with $M_0,M_1>0$. We use the class-conditional
second-moment matrices
\begin{equation}
    \bm{R}_c
    =\mathbb{E}\!\left[
       \bm{x}\bm{x}^{\dagger}\mid b=c\right]
    =\frac{1}{M_c}\sum_{k\in\mathcal{K}_c}
       \bm{x}_k\bm{x}_k^{\dagger},\qquad c\in\{0,1\}.
    \label{eq:app_class_moments}
\end{equation}
The expectation in Eq.~\eqref{eq:app_class_moments} is therefore taken over
symbol observations belonging to a given bit class, \emph{not} over optical
ports. The matrix entries are
\begin{equation}
    [\bm{R}_c]_{ij}
    =\frac{1}{M_c}\sum_{k\in\mathcal{K}_c}
       x_{k,i}x_{k,j}^{*}.
    \label{eq:app_class_moment_entries}
\end{equation}
Diagonal entries represent class-conditional mean powers at individual
ports, whereas off-diagonal entries retain their complex mutual field
correlations. These are uncentred second moments, not covariance matrices:
subtracting the class-conditional field means would in general change the
intensities predicted by square-law detection.

The unconditional second moment and the class-contrast matrix are
\begin{equation}
    \begin{aligned}
       \bm{R}&=p_0\bm{R}_0+p_1\bm{R}_1
             =\frac{1}{M}\sum_{k=1}^{M}\bm{x}_k\bm{x}_k^{\dagger},\\
       \bm{D}&=\bm{R}_1-\bm{R}_0.
    \end{aligned}
    \label{eq:app_unconditional_and_contrast}
\end{equation}
Both $\bm{R}_c$ and $\bm{R}$ are Hermitian positive semidefinite, since for
any row vector $\bm{w}\in\mathbb{C}^{1 \times N}$,
\begin{equation}
    \bm{w}\bm{R}_c\bm{w}^{\dagger}
    =\frac{1}{M_c}\sum_{k\in\mathcal{K}_c}
       |\bm{w}\bm{x}_k|^2\geq 0.
    \label{eq:app_moment_psd}
\end{equation}
The difference $\bm{D}$ is also Hermitian, although it need not be
positive semidefinite.

\paragraph{Contrast under coherent square-law detection.}
For a complex optical projection $\bm{w}\in\mathbb{C}^{N}$, ideal coherent
combination followed by square-law detection yields, for sample $k$,
\begin{equation}
    q_k(\bm{w})
    =\left|\bm{w}\bm{x}_k\right|^2
    =\bm{w}\bm{x}_k\bm{x}_k^{\dagger}\bm{w}^{\dagger}.
    \label{eq:app_intensity}
\end{equation}
The corresponding mean intensity for class $c$ is therefore
\begin{equation}
    \begin{aligned}
    \mu_c(\bm{w})
    &=\frac{1}{M_c}\sum_{k\in\mathcal{K}_c}q_k(\bm{w})\\
    &=\bm{w}\left(
       \frac{1}{M_c}\sum_{k\in\mathcal{K}_c}
       \bm{x}_k\bm{x}_k^{\dagger}\right)\bm{w}^{\dagger}\\
    &=\bm{w}\bm{R}_c\bm{w}^{\dagger}.
    \end{aligned}
    \label{eq:app_conditional_intensity}
\end{equation}
Consequently, the difference between the class-conditional mean
intensities is
\begin{equation}
    \mu_1(\bm{w})-\mu_0(\bm{w})
       =\bm{w}\bm{D}\bm{w}^{\dagger},
    \label{eq:app_intensity_difference}
\end{equation}
while the unconditional mean intensity along the same projection is
\begin{equation}
    \overline{\mu}(\bm{w})
    =p_0\mu_0(\bm{w})+p_1\mu_1(\bm{w})
    =\bm{w}\bm{R}\bm{w}^{\dagger}.
    \label{eq:app_mean_intensity}
\end{equation}
A direct maximisation of the absolute difference in
Eq.~\eqref{eq:app_intensity_difference} would favour arbitrarily large
projection amplitudes, since replacing $\bm{w}$ by $a\bm{w}$ multiplies
that difference by $|a|^2$. To compare projections independently of their
common intensity scale, we define the relative contrast
\begin{equation}
    \mathcal{C}(\bm{w})
      =\frac{|\mu_1(\bm{w})-\mu_0(\bm{w})|}
             {\overline{\mu}(\bm{w})}
      =\frac{|\bm{w}\bm{D}\bm{w}^{\dagger}|}
             {\bm{w}\bm{R}\bm{w}^{\dagger}},
    \label{eq:app_relative_contrast}
\end{equation}
for projections with nonzero mean intensity. The quotient is unchanged
under $\bm{w}\mapsto a\bm{w}$ for any nonzero complex scalar $a$.

\paragraph{Constrained optimisation and the generalised eigenproblem.}
Assume first that $\bm{R}$ is nonsingular and hence positive definite.
Because Eq.~\eqref{eq:app_relative_contrast} is invariant under scaling of
$\bm{w}$, we may impose $\bm{w}\bm{R}\bm{w}^{\dagger}=1$.
To handle the absolute value, consider both signs $s\in\{+1,-1\}$ and
maximise $s\bm{w}\bm{D}\bm{w}^{\dagger}$ under this constraint. The Lagrangian when we want to maximise $s\bm{w}\bm{D}\bm{w}^{\dagger}$ under the constraint $\bm{w}\bm{R}\bm{w}^{\dagger}=1$ is
\begin{equation}
    \mathcal{L}_s(\bm{w},\gamma)
    =s\bm{w}\bm{D}\bm{w}^{\dagger}
      -\gamma\bigl(\bm{w}\bm{R}\bm{w}^{\dagger}-1\bigr),
    \label{eq:app_lagrangian}
\end{equation}
where $\gamma\in\mathbb{R}$. Treating $\bm{w}$ and $\bm{w}^{*}$ as
independent variables in the complex derivative gives
\begin{equation}
    \frac{\partial\mathcal{L}_s}{\partial\bm{w}}
    =s\bm{D}\bm{w}^{\dagger}-\gamma\bm{R}\bm{w}^{\dagger}=\bm{0}.
    \label{eq:app_stationarity}
\end{equation}
Introducing the signed eigenvalue $\lambda=\gamma/s$ (noting that
$s^{-1}=s$) yields the Hermitian generalised eigenvalue problem
\begin{equation}
    \boxed{\bm{D}\bm{w}_i^{\dagger}=\lambda_i\bm{R}\bm{w}_i^{\dagger}.}
    \label{eq:app_generalised_eigenproblem}
\end{equation}
(Note that $\bm{w}_i$ is not the $i$-th component of $\bm{w}$, but rather the $i$-th generalised eigenvector of this problem). Multiplying Eq.~\eqref{eq:app_generalised_eigenproblem} from the left by
$\bm{w}_i$ shows that the corresponding eigenvalue is exactly the
\emph{signed} relative contrast,
\begin{equation}
    \lambda_i=
      \frac{\bm{w}_i\bm{D}\bm{w}_i^{\dagger}}
           {\bm{w}_i\bm{R}\bm{w}_i^{\dagger}}.
    \label{eq:app_eigenvalue_quotient}
\end{equation}
The sign distinguishes a direction in which class 1 is brighter from one
in which class 0 is brighter; both can be useful for symbol separation.

\paragraph{Whitening and selection of the largest-magnitude eigenvalue.}
Because $\bm{R}$ is Hermitian positive definite, it possesses a unique
Hermitian positive-definite square root $\bm{R}^{1/2}$ and inverse square
root $\bm{R}^{-1/2}$. Define the whitened row vector
$\bm{v}=\bm{w}\bm{R}^{1/2}$, or equivalently
$\bm{w}=\bm{v}\bm{R}^{-1/2}$. Substituting this transformation into
Eq.~\eqref{eq:app_generalised_eigenproblem} gives
\begin{equation}
    \bm{D}\bm{R}^{-1/2}\bm{v}_i^{\dagger}
    =\lambda_i\bm{R}^{1/2}\bm{v}_i^{\dagger}.
    \label{eq:app_substituted_eigenproblem}
\end{equation}
Left-multiplication by $\bm{R}^{-1/2}$ yields
\begin{equation}
    \underbrace{\bm{R}^{-1/2}\bm{D}\bm{R}^{-1/2}}_{\displaystyle\bm{A}_R}
          \bm{v}_i^{\dagger}=\lambda_i\bm{v}_i^{\dagger},
    \label{eq:app_whitened_eigenproblem}
\end{equation}
where $\bm{A}_R$ is Hermitian. The Rayleigh quotient transforms in the
same way:
\begin{equation}
    \frac{\bm{w}\bm{D}\bm{w}^{\dagger}}
         {\bm{w}\bm{R}\bm{w}^{\dagger}}
    =\frac{\bm{v}\bm{A}_R\bm{v}^{\dagger}}
          {\bm{v}\bm{v}^{\dagger}}.
    \label{eq:app_whitened_quotient}
\end{equation}
To identify its global extrema, let the spectral decomposition of the
Hermitian matrix be
$\bm{A}_R=\bm{U}\operatorname{diag}(\lambda_1,\ldots,\lambda_N)
\bm{U}^{\dagger}$, with orthonormal (column )eigenvectors $\bm{u}_i$.
Writing $\bm{v}^{\dagger}=\sum_{i=1}^{N}a_i\bm{u}_i$ gives
\begin{equation}
    \frac{\bm{v}\bm{A}_R\bm{v}^{\dagger}}
         {\bm{v}\bm{v}^{\dagger}}
    =\frac{\sum_{i=1}^{N}\lambda_i|a_i|^2}
          {\sum_{i=1}^{N}|a_i|^2}.
    \label{eq:app_weighted_eigenvalues}
\end{equation}
This is a weighted average of real eigenvalues with nonnegative weights.
Its minimum and maximum are thus the smallest and largest eigenvalues of
$\bm{A}_R$, respectively. Maximising the \emph{absolute} relative contrast
selects the extremum with largest magnitude:
\begin{equation}
    \boxed{\lambda_R
      =\max_{\bm{w}\neq\bm{0}}
        \frac{|\bm{w}\bm{D}\bm{w}^{\dagger}|}
             {\bm{w}\bm{R}\bm{w}^{\dagger}}
      =\max_{i}|\lambda_i(\bm{A}_R)|.}
    \label{eq:app_optimal_contrast}
\end{equation}
If $\bm{v}_{*}$ is an eigenvector associated with the eigenvalue of
largest absolute magnitude, the corresponding optical projection direction
is $\bm{w}_{*}=\bm{v}_{*}\bm{R}^{-1/2}$, up to arbitrary nonzero complex
scaling. This gives the strongest relative mean-intensity difference
under an unconstrained coherent projection.

\subsection{Quadratic target accessibility $J_H$}
\label{subsec:J_H}

Class contrast alone does not establish how accurately a reservoir can reproduce the desired equalisation target. A second test asks whether that target is accessible to an unrestricted quadratic function of the optical fields after mixing in the reservoir, before imposing the rank-one restriction of the physical detector. This follows the broader feature-space perspective of kernel methods and task-dependent information-processing capacity: non-linear targets may become linearly predictable after lifting the observed state into an appropriate feature space \cite{scholkopf2002learning,dambre2012information}. Here the lifting is explicit and its feature class is restricted to Hermitian quadratic functions of the complex optical state. We introduce a real feature vector $\bm{\phi}(\bm{x})\in\mathbb{R}^{N^2}$ containing all independent coordinates of the Hermitian outer product $\bm{x}\bm{x}^{\dagger}$: the $N$ intensities $|x_i|^2$ and, for every $i<j$, the quantities $2\operatorname{Re}(x_i x_j^*)$ and $-2\operatorname{Im}(x_i x_j^*)$. With a suitable real coefficient vector $\bm{h}$, the full quadratic predictor can be written as
\begin{equation}
\widehat y_{\bm{H}}(\bm{x})
=\bm{h}^{\mathsf T}\bm{\phi}(\bm{x})+\beta
=\bm{x}^{\dagger}\bm{H}\bm{x}+\beta,
\qquad\bm{H}=\bm{H}^{\dagger}.
\label{eq:hermitian_quadratic_predictor}
\end{equation}
The coefficient vector and intercept are fitted by ridge-regularised least squares using the training samples, following the established regularised least-squares approach for ill-conditioned or correlated predictors \cite{hoerl1970ridge}. Upon centering the features and targets, the coefficients satisfy the closed-form normal equations \cite{hoerl1970ridge}
\begin{equation}
\left[\operatorname{Cov}(\bm{\phi})+\rho\bm{I}\right]\bm{h}
=\operatorname{Cov}(\bm{\phi},y),\qquad
\beta=\overline y-\bm{h}^{\mathsf T}\overline{\bm{\phi}},
\label{eq:hermitian_ridge_fit}
\end{equation}
where $\rho$ is the regression ridge parameter. Importantly, this is a  reference readout: it has $N^2$ independent quadratic coefficients, whereas a single optical detector does not.

We evaluate the fitted predictor on an evaluation split and define
\begin{equation}
J_H=1-\frac{\operatorname{MSE}(\widehat y_{\bm{H}},y)}
{\operatorname{Var}(y)}.
\label{eq:J_H}
\end{equation}
A value near unity indicates that the task target can be accurately reconstructed from the full Hermitian quadratic feature space. A low or negative value indicates poor held-out reconstruction; the latter is possible because Eq.~\eqref{eq:J_H} is an $R^2$-type score, not a bounded similarity coefficient. 

However, this term measures quadratic task accessibility, but does not establish whether the fitted operator can be implemented by the actual coherent readout, which is what we will study next.

\subsection{Rank-one concentration of the task operator $C_{R1}$}
\label{subsec:C_R1}

The last step relates the general quadratic target representation to the restricted optical measurement derived in Eq.~\eqref{eq:rank_one_kernel}. A direct eigendecomposition of $\bm{H}$ would depend on the relative scale and correlations of the detector fields. We therefore express the fitted kernel in coordinates normalised by the state second moment,
\begin{equation}
\widetilde{\bm{H}}=\bm{R}^{1/2}\bm{H}\bm{R}^{1/2}
=\bm{Q}\,\operatorname{diag}(\eta_1,\ldots,\eta_N)\bm{Q}^{\dagger},
\label{eq:whitened_task_kernel}
\end{equation}
with real eigenvalues $\eta_i$. The concentration of the squared eigenvalue spectrum in its dominant mode is
\begin{equation}
C_{R1}=\frac{\max_i |\eta_i|^2}{\sum_j|\eta_j|^2},
\label{eq:C_R1}
\end{equation}
provided the denominator is nonzero. Since $\max_i|\eta_i|^2 \leq \sum_{j=1}^{N}|\eta_j|^2
\leq N\max_i|\eta_i|^2$, we can divide this inequality by  $\max_i|\eta_i|^2$ and take the reciprocal to obtain
\begin{equation}
\frac{1}{N}\leq
\frac{\max_i|\eta_i|^2}
{\sum_{j=1}^{N}|\eta_j|^2}
\leq 1.
\end{equation}
It approaches unity when the task-predictive quadratic operator is dominated by one eigenmode, and decreases when its spectral weight is distributed over several directions.

This quantity has a useful algebraic interpretation based on the classical optimal low-rank approximation theorem of Eckart and Young \cite{eckart1936approximation}. Among all signed Hermitian rank-one matrices, the best approximation to $\widetilde{\bm{H}}$ in Frobenius norm retains its eigenmode of largest absolute eigenvalue, giving
\begin{equation}
\min_{\substack{\bm{K}=\alpha\bm{q}\bm{q}^{\dagger}\\
\alpha\in\mathbb{R},\ \|\bm{q}\|=1}}
\frac{\|\widetilde{\bm{H}}-\bm{K}\|_{F}^{2}}
{\|\widetilde{\bm{H}}\|_{F}^{2}}
=1-C_{R1}.
\label{eq:best_rankone_frobenius}
\end{equation}
Thus, $C_{R1}$ describes the extent to which the fitted task kernel is spectrally compressible to one quadratic mode.

\subsection{Combined score}
\label{subsec:S3_combined}

 We combine these three complementary quantities in the following multiplicative diagnostic
\begin{equation}
\boxed{S_3=\lambda_R\,J_H\,C_{R1}.}
\label{eq:S3}
\end{equation}
The factors serve different roles: $\lambda_R$ probes the strongest normalised symbol-class contrast available in the optical fields; $J_H$ tests whether the desired target is accessible through general quadratic functions of those fields; and $C_{R1}$ tests whether the fitted quadratic dependence is concentrated in one rank-one mode. Their product favours configurations for which all three properties are jointly satisfied, rather than those that excel at one property alone. The multiplicative form is an empirical design hypothesis, not a derived bound on achievable error.

\section{Correlation between the analytical score and equalisation performance}
\label{sec:predictive_validation}

We test whether larger values of $S_3$ correspond to lower equalisation error after training the readout. The two quantities are obtained differently: $S_3$ uses class-conditioned state statistics, a closed-form fit in the unrestricted quadratic feature space and the resulting kernel spectrum, whereas the reported mean-squared error (MSE) is measured after optimising the constrained coherent readout. Both quantities are evaluated on the same equalisation task, so the comparison directly tests whether the diagnostic can rank architectures by the performance attainable with coherent readout. It establishes an empirical association, not a calibrated mapping to absolute MSE.

\subsection{Simulation framework}
We use a hybrid simulation framework, following Ref.~\cite{vanassche2026nodereduction}. VPIphotonics \cite{VPI} generates 28-Gbaud non-return-to-zero on--off-keyed optical waveforms after fibre transmission, including chromatic dispersion, nonlinear propagation and optical noise. The complex received fields are supplied to a passive silicon-nitride circuit model in Photontorch \cite{photontorch}, sampled at eight points per symbol. The reference network comprises eight nodes in a $4\times2$ four-port configuration; each node is described by an effective $3\times3$ scattering response, with the corresponding optical mixing implementable using cascaded $2\times2$ MMI couplers. Interconnecting waveguides account for group delay, phase accumulation and propagation loss. Their nominal delay is half a symbol period, except where delays are explicitly varied. Random internal phases distinguish reservoir realisations and account for fabrication variations.

For the correlation sweeps, we use $8{,}000$ symbols for training and $32{,}768$ for evaluation, with distinct generated sequences using a Mersenne-Twister algorithm. Fibre lengths span $80$--$140$~km, with launch powers of $0$ and $15$~dBm and nominal transmitter/receiver OSNRs of $50/30$~dB. For each network configuration and temporal alignment, we calculate $S_3$ from the complex states and task targets, and independently optimise the coherent readout to determine its achievable MSE and BER. Readout outputs are temporally aligned and assessed at the symbol decision points.

\subsection{Correlation across physical and operating conditions}
\label{subsec:cross_condition_validation}

\begin{figure}[p]
  \centering
  \includegraphics[width=\linewidth]{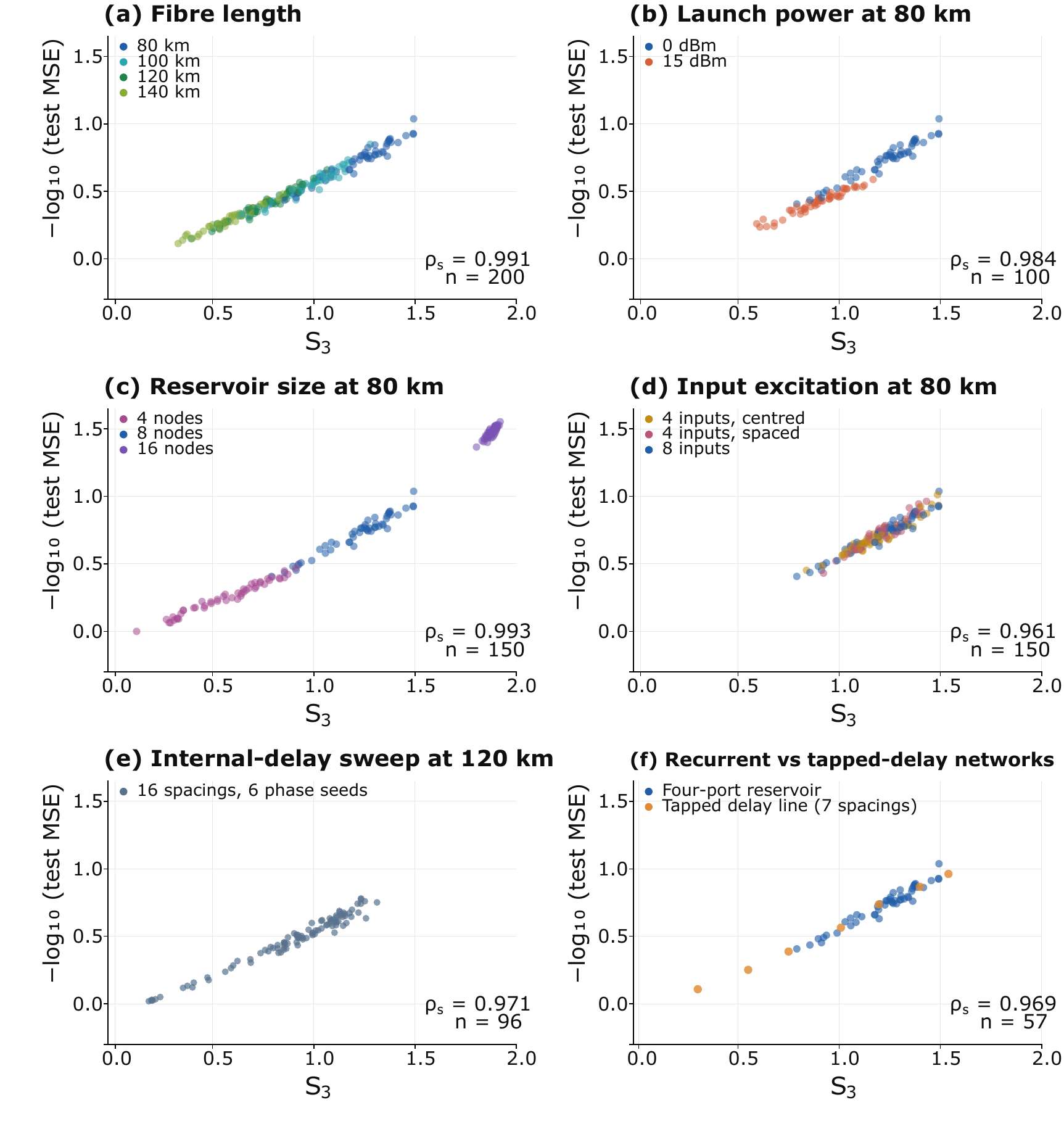}
  \caption{Relationship between the three-factor diagnostic $S_3$ and the mean-squared error (MSE) after training the optical readout. Higher values on either axis indicate better performance. \textbf{(a)} Fibre lengths of 80--140\,km; each point is the best-MSE alignment shift for one of 50 network realisations per length ($n=200$). \textbf{(b)} Launch powers of 0 and 15\,dBm at 80\,km, again with one best-MSE shift per network realisation ($n=100$). \textbf{(c)} Reservoir sizes of 4, 8 and 16 nodes, with one best-MSE shift per realisation ($n=150$). \textbf{(d)} Four-input centred, four-input spaced and eight-input excitation, with one best-MSE shift per realisation ($n=150$). \textbf{(e)} Uniform internal-delay factors of $0.125$--$2\,T_{\mathrm{bit}}$ across six phase realisations at 120\,km; each point reports the selected trained-readout operating shift ($n=96$). \textbf{(f)} Eight-node four-port reservoir compared with an eight-tap optical delay line having seven tap spacings at 80\,km. The four-port points are the best-MSE shifts for 50 network realisations; the delay-line points are the best-MSE shifts for the seven tap spacings ($n=57$ total). Annotations give pooled Spearman correlations within each panel.}
  \label{fig:s3_six_scenarios}
\end{figure}

We evaluate the score--performance relationship under six complementary variations in the optical processing system. For each of the first four comparisons, we scan across nine operating conditions, each evaluated for 50 network realisations and 51 symbol-alignment shifts. To emphasise architecture-level rather than shift-level behaviour, Fig.~\ref{fig:s3_six_scenarios} retains, for each geometry in panels (a)--(d), only the shift that yields the smallest trained-readout MSE and plots the corresponding value of $S_3$. In each of its six panels, Figure~\ref{fig:s3_six_scenarios} plots $-\log_{10}(\mathrm{MSE})$ against the analytical score $S_3$, so that larger values indicate both a larger score and better equalisation. We use the pooled Spearman's rank correlation, $\rho_{\mathrm S}$, to quantify the monotonic relationship without requiring it to be linear.

The score is strongly associated with equalisation performance in all four initial comparisons. The correlations are $\rho_{\mathrm S}=0.991$ across fibre lengths [Fig.~\ref{fig:s3_six_scenarios}(a)], $0.984$ across launch powers [Fig.~\ref{fig:s3_six_scenarios}(b)], $0.993$ across reservoir sizes [Fig.~\ref{fig:s3_six_scenarios}(c)] and $0.961$ across input configurations [Fig.~\ref{fig:s3_six_scenarios}(d)]. These variations probe different aspects of the optical computation. Changing the fibre length or launch power modifies the input waveform that must be equalised; changing the number of reservoir nodes modifies the available optical state space; and changing the excited input ports alters which combinations of propagation paths are driven. Despite these changes, geometries with a larger analytical score consistently tend to yield smaller trained-readout MSE.

The input-excitation comparison is especially informative. The two forms of excitation under investigation are 'centered', where only the central four nodes are excited, and 'spaced', where four nodes are excited such that their total distance from each other in the network is maximised. The four-input configurations excite different subsets of the same optical network, changing the complex state distributions from which all three factors are calculated. Nevertheless, their score--performance relationships remain close to that of eight-input excitation. More generally, the overlapping trends in Fig.~\ref{fig:s3_six_scenarios}(a)--(d) indicate that $S_3$ is not simply a ranking of a single predetermined geometry or excitation pattern: it responds to how each resulting optical representation supports the equalisation task.

\subsection{Variation of internal dynamics and network topology}
\label{subsec:topology_validation}

The correlations in Fig.~\ref{fig:s3_six_scenarios}(a)--(d) establish the relationship over changes in transmission conditions and the available optical state space, but mostly within one family of four-port network geometries. We therefore now consider two changes to the underlying temporal representation. First, we vary all internal waveguide delays uniformly from $0.125$ to $2\,T_{\mathrm{bit}}$ in 16 steps of $0.125\,T_{\mathrm{bit}}$. For each step, we study six phase realisations to reflect fabrication tolerances. The readout is trained over the available symbol-alignment shifts, and the diagnostic is evaluated at the selected best shift. Across the resulting 96 configurations, $S_3$ remains strongly correlated with equalisation performance ($\rho_{\mathrm S}=0.971$; Fig.~\ref{fig:s3_six_scenarios}(e)). The association therefore persists when the recurrence timescale is varied, albeit with a score evaluated only at the selected optimal shift for each configuration.

Next, we replace the recurrent reservoir with a passive eight-tap optical delay line. The delay-line states consist of differently delayed copies of the optical input, rather than the recurrent mixtures generated by the four-port network, but both are evaluated using coherent optical combination and square-law detection. The tapped-delay-line dataset covers seven tap spacings; for each spacing we retain the shift with the smallest trained-readout MSE. Pooling these seven delay-line geometries with the 50 four-port reference geometries yields a strong score--performance association ($\rho_{\mathrm S}=0.969$; Fig.~\ref{fig:s3_six_scenarios}(f)). Their trends overlap despite different propagation topologies and therefore different dynamics. These observations suggest that $S_3$ captures properties of task-conditioned optical states and the optical readout beyond recurrent four-port connectivity.

\subsection{Ablation of the three-factor score}
\label{subsec:ablation}

\begin{figure}[t]
  \centering
  \includegraphics[width=\linewidth]{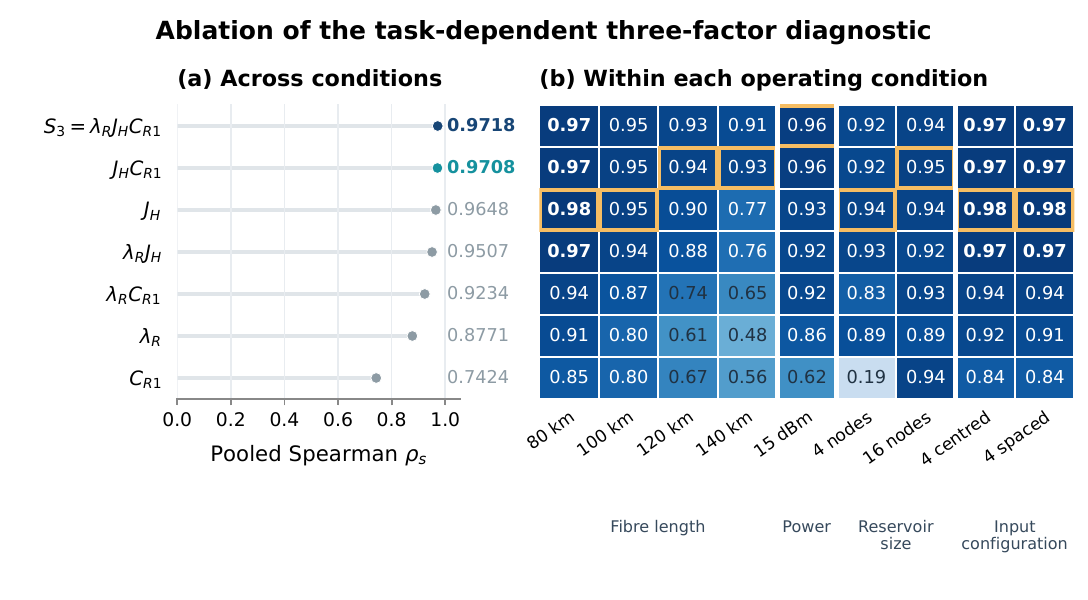}
  \caption{Ablation of the three-factor score across the 22\,950 four-port configuration--shift pairs from the nine operating conditions used in panels (a)--(d) of Fig.~\ref{fig:s3_six_scenarios}. \textbf{(a)} Pooled Spearman correlations between $-\log_{10}(\mathrm{MSE})$ and the individual factors or their products. \textbf{(b)} Corresponding correlations within each operating condition. Gold outlines indicate the highest correlation within each condition.}
  \label{fig:s3_ablation}
\end{figure}

The six-panel comparison shows that $S_3$ remains predictive across diverse optical conditions and architectures, but does not by itself show whether all three factors are needed. We therefore perform an ablation study over all 22\,950 configuration--shift pairs from the first nine operating conditions. Figure~\ref{fig:s3_ablation} summarises the resulting Spearman correlations for the individual factors and their products.

The full product $S_3=\lambda_R J_H C_{R1}$ gives the highest pooled correlation, $\rho_{\mathrm S}=0.9718$ [Fig.~\ref{fig:s3_ablation}(a)], slightly above $J_HC_{R1}$ ($0.9708$) and above the individual accessibility term $J_H$ ($0.9648$). The other combinations are progressively less predictive, with $\lambda_R$ and $C_{R1}$ alone yielding substantially weaker pooled correlations of $0.8771$ and $0.7424$, respectively. This indicates that neither symbol-class contrast nor rank-one concentration alone is sufficient to rank architectures reliably across the full operating space.

Within individual operating conditions, however, the best-performing diagnostic is not identical in every case [Fig.~\ref{fig:s3_ablation}(b)]. The accessibility term $J_H$ gives the largest within-condition correlation at 80 and 100\,km, for the four-node reservoir, and for both four-input excitation schemes. The reduced product $J_HC_{R1}$ is strongest at 120 and 140\,km and for the 16-node reservoir, whereas the full product $S_3$ is best at 15\,dBm. The ablation therefore supports two conclusions. First, $J_H$ provides the dominant predictive contribution, and $C_{R1}$ adds useful information in several challenging conditions. Second, including $\lambda_R$ improves robustness across the pooled dataset, even though it is not the strongest term in every individual condition. This condition dependence is precisely why we retain the full multiplicative score: it offers the most reliable overall ranking across the broad screening space considered here.

\section{Score-guided inverse design and transfer across phase realisations}
\label{sec:inverse_design}

The strong association between $S_3$ and trained-readout performance suggests a route to designing optical architectures without repeatedly solving the weight readout problem. Instead of selecting the physical parameters of a network by minimising the equalisation error after each readout fit, we use the analytical score as the architecture-search objective. This changes the role of supervised optimisation: task labels are still used to construct the diagnostic, but iterative optimisation of the physical readout is reserved for evaluating the resulting designs rather than being required at every step of architecture search. The advantage is particularly relevant when exploring combinations of waveguide delays and optical input configurations, for which conventional task-loss optimisation entails a nested search over the network and its trainable readout.

\subsection{Design degrees of freedom}
\label{subsec:design_protocol}

We consider three sets of physical design variables: the internal reservoir delays ($R$), which determine the temporal mixing and recurrence; the complex input weights ($I$), which determine how the reservoir is excited; and the readout-path delays ($O$), which determine which temporal components reach the coherent combiner together. These parameters modify the state representation or its temporal presentation to the detector. They are distinct from the complex readout weights, which are fitted after the optical architecture is selected. In each design search, the adjustable structural parameters are chosen to maximise $S_3$ using a CMA-ES algorithm. 

The resulting geometry is then fixed for a transfer experiment, where we evaluate five different optimisation configurations (detailed below) over ten unseen internal-phase realisations, not present during training of the design variables. The optical input and readout weights are refitted for each realisation, since each of these represents an independently fabricated chip. The comparison comprises a uniform-delay reference with an internal delay of $0.875T_{\mathrm{bit}}$, an internal-delay-optimised design ($R$, for 'reservoir'), a jointly optimised internal-delay and input configuration ($R+I$), an input and readout-delay design ($O+I$), and a jointly optimised internal-delay, input and readout configuration ($R+O+I$). We report the resulting evaluation MSE, bit-error ratio (BER), and optical insertion loss from the architecture input to the field immediately before the photodetector. The latter is evaluated for the MSE-selected readout, not by separately minimising optical insertion loss.

\subsection{Equalisation performance and optical transmission}
\label{subsec:design_transfer}

\begin{figure}[t]
  \centering
  \includegraphics[width=1.1\linewidth]{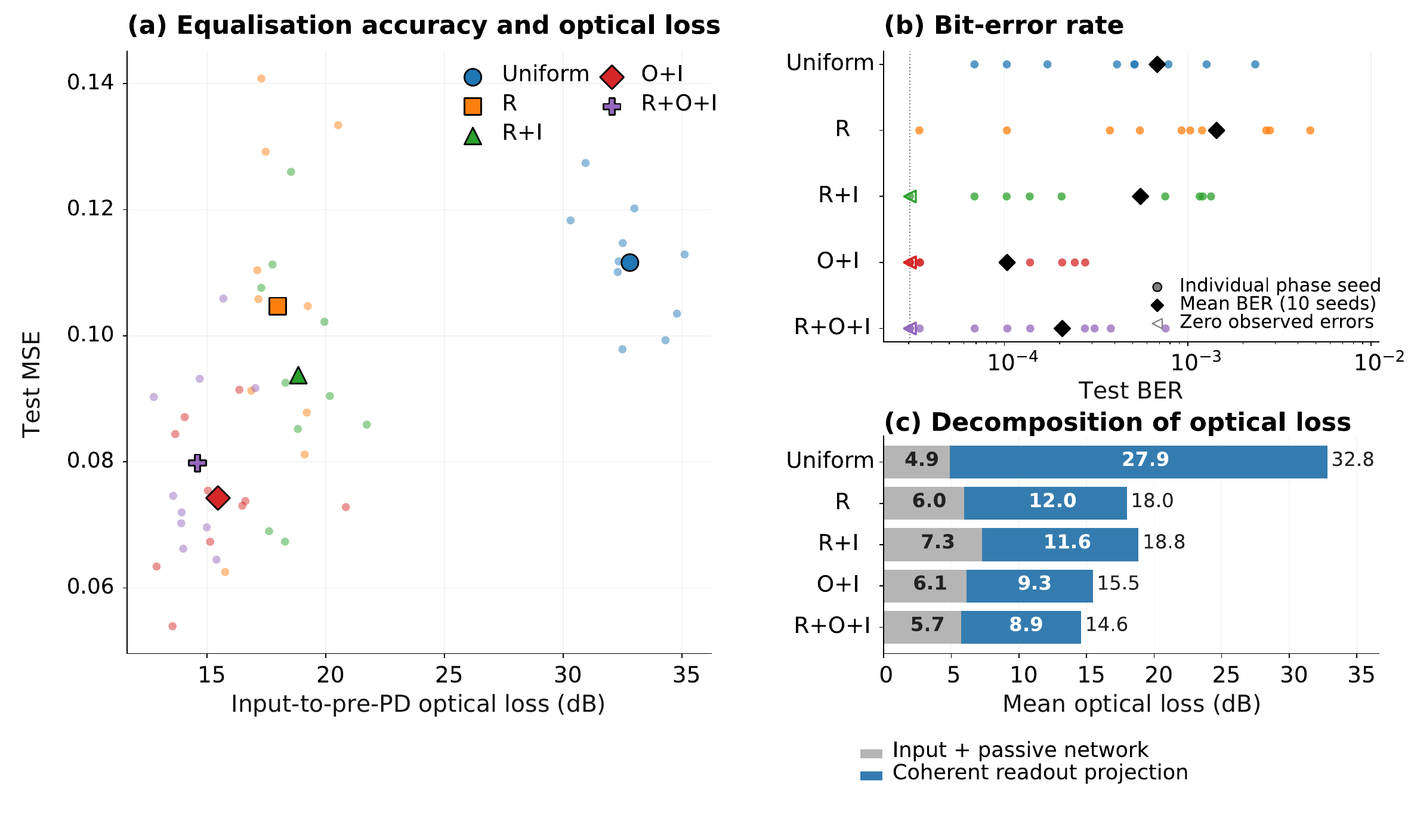}
  \caption{Transfer of score-guided photonic designs to ten unseen internal-phase realisations. Each coloured point represents one phase realisation; large symbols with black outlines denote architecture-wise means. The spread of individual points indicates sensitivity to internal-phase variations, while the consistently lower test MSE and/or optical loss, together with the improved worst-case performance of the relevant configurations across all ten unseen realisations, demonstrate transfer of the optimised designs beyond the phase realisations used during optimisation. \textbf{(a)} Test MSE versus input-to-pre-photodetector optical loss for the uniform ($0.875T_{\mathrm{bit}}$), $R$, $R+I$, $O+I$ and $R+O+I$ configurations. \textbf{(b)} Corresponding evaluation bit-error rates (BERs), on a logarithmic scale. Coloured circles are individual phase realisations, and black diamonds mark the arithmetic mean of the ten measured BER values for each architecture. Open left-pointing markers identify zero observed errors, placed at the one-error resolution ($1/32768$) for visualisation only; the original zero values are retained in the means. \textbf{(c)} Mean optical-loss decomposition into input/passive-network contributions and the coherent readout-projection term, evaluated at the MSE-selected readout operating point. Lower values are favourable in all panels.}
  \label{fig:inverse_design}
\end{figure}

Figure~\ref{fig:inverse_design} summarises the ten phase realisations for each design. Panel (a) plots evaluation MSE against optical loss. The uniform reference occupies the high-error, high-loss region, with a mean MSE of $0.1116$ and mean loss of $32.8$~dB. Optimising only the internal delays reduces the mean loss to $18.0$~dB, but produces only a modest MSE improvement (mean $0.1047$). Adding input optimisation improves the mean MSE to $0.0938$ with $18.8$~dB mean loss. This shows that lowering optical loss and improving equalisation are related but distinct outcomes: substantial transmission improvements do not, on their own, guarantee equally substantial reductions in prediction error.

The largest improvement in equalisation is obtained with $O+I$. Its mean evaluation MSE is $0.0743$, a reduction of $33.5\%$ relative to the uniform reference; mean BER decreases from $6.82\times10^{-4}$ to $1.03\times10^{-4}$, and mean optical loss decreases by $17.3$~dB to $15.5$~dB. Both MSE and optical loss improve for all ten unseen phase realisations. Jointly optimising all three groups of parameters ($R+O+I$) produces a mean MSE of $0.0798$ and a mean loss of $14.6$~dB, corresponding to a $28.5\%$ reduction in MSE and an $18.2$~dB reduction in optical loss relative to the reference. This architecture also improves both quantities for every tested phase realisation. The $O+I$ configuration therefore gives the best mean equalisation performance among those examined, whereas $R+O+I$ gives the smallest mean optical loss; adding design degrees of freedom does not automatically improve every performance measure. Since the design-space of the $O+I$ configuration is a subset of the design-space of the $R+O+I$ configuration, it is clear that the superior performance in MSE of $O+I$ should also have been achieved, if not improved upon, by the $R+O+I$ configuration. The reason this is not the case here, is that the training was performed on $S_3$. While the full reconfigurability achieved a higher $S_3$-score, and better MSE on the training seed, it turns out this higher score suffers more from overfitting compared to the other configuration, resulting in slightly lower average MSE.

BER provides a distinct endpoint for symbol decisions [Fig.~\ref{fig:inverse_design}(b)] and does not simply mirror the MSE ordering. The $R$ configuration, for example, reduces mean MSE slightly relative to the uniform reference while exhibiting a higher mean BER ($1.44\times10^{-3}$). By contrast, $O+I$ reduces the mean BER by a factor of approximately $6.6$, with lower BER than the uniform reference for all ten phase realisations. MSE measures continuous-valued reconstruction, whereas BER depends on the decision threshold and the distribution of individual symbol errors. Several optimised configurations have phase realisations with zero observed errors on $32\,768$ tested bits; these values are finite-sample observations, not evidence of zero underlying error probability.

\subsection{Origin and limits of the optical-loss advantage}
\label{subsec:projection_loss}

We separate the losses into two separate factors: input + passive network loss, and coherent readout projection. The input + passive network loss include all physical component losses: waveguide losses in the reservoir (which can vary due to the optimised delays) and multi-mode interferometer insertion losses. The optimised amplitudes of the input weights are also taken into account here. The final value is calculated by comparing the input power and the power obtained by summing the intensities of each readout state. The coherent readout projection on the other hand is the loss incurred by the amplitude of the weights and the resulting interference in readout layer before the photodiode. 
The optical-loss reduction seen in Fig.~\ref{fig:inverse_design}(c) is not principally explained by decreasing passive component loss. The uniform reference has a mean input-plus-reservoir contribution of $4.9$~dB and a mean coherent readout-projection loss of $27.9$~dB. For $O+I$, these contributions become $6.1$ and $9.3$~dB, respectively. The $18.6$~dB improvement in the projection contribution thus more than accounts for the $17.3$~dB reduction in total loss, while the passive-network contribution is slightly higher. The $R+O+I$ architecture follows the same pattern, with mean projection loss of $8.9$~dB and mean total loss of $14.6$~dB. These results indicate that favourable architectures allow the trained coherent readout to extract a larger fraction of the available optical power as a side effect of reconstructing the target more accurately. 

This result is notable because optical loss does not enter the three-factor objective as an explicit penalty. These losses are observed for the designs and their MSE-selected readouts; optical loss is neither included in $S_3$ nor directly predicted by it. Moreover, the relative advantage of $R+O+I$ over $O+I$ is small and varies across phase realisations: their mean-loss difference is $0.9$~dB, while $O+I$ has the lower mean MSE. A possible explanation for this phenomena might be that through breaking the symmetry in the reservoir system, good equalisation can be achieved with higher power throughput. When simulating different architectures, it turned out that in general the optical losses for architectures with many different internal- and readout lengths were significantly lower compared with a completely symmetric architecture. Combining this fact with being able to train these hyperparameters efficiently using the analytical score, this enables us to design reservoirs which are lower in loss and better in performance.

\subsection{Computational cost of analytical architecture screening}
\label{subsec:runtime_screening}

The analytical score replaces repeated optimisation of the nonconvex coherent readout with class-conditioned field statistics and a closed-form Hermitian quadratic fit. This provides a computational advantage when the performance of many candidate temporal alignments must be assessed for a fixed optical network. To quantify this time reduction, we benchmarked $S_3$ evaluation against an LBFGS physical-readout training on the same precomputed optical states. CMA-ES and Adam optimisation of the readout were also investigated, but they were slower or worse in terms of test error respectively. The experiment was performed using an NVIDIA GeForce RTX 4060 laptop GPU. It considered 5 different four-port reservoirs with $4$, $8$, $16$, $32$ and $48$ states following $140$~km of fibre transmission. For each architecture, we evaluated $20$ temporal shifts between $0$ and $80$ samples, yielding $100$ paired timing records. All physical-readout optimisation runs were marked converged by the benchmark implementation; the recorded numbers of optimiser evaluations varied between configurations.

\begin{figure}[t]
  \centering
  \includegraphics[width=\linewidth]{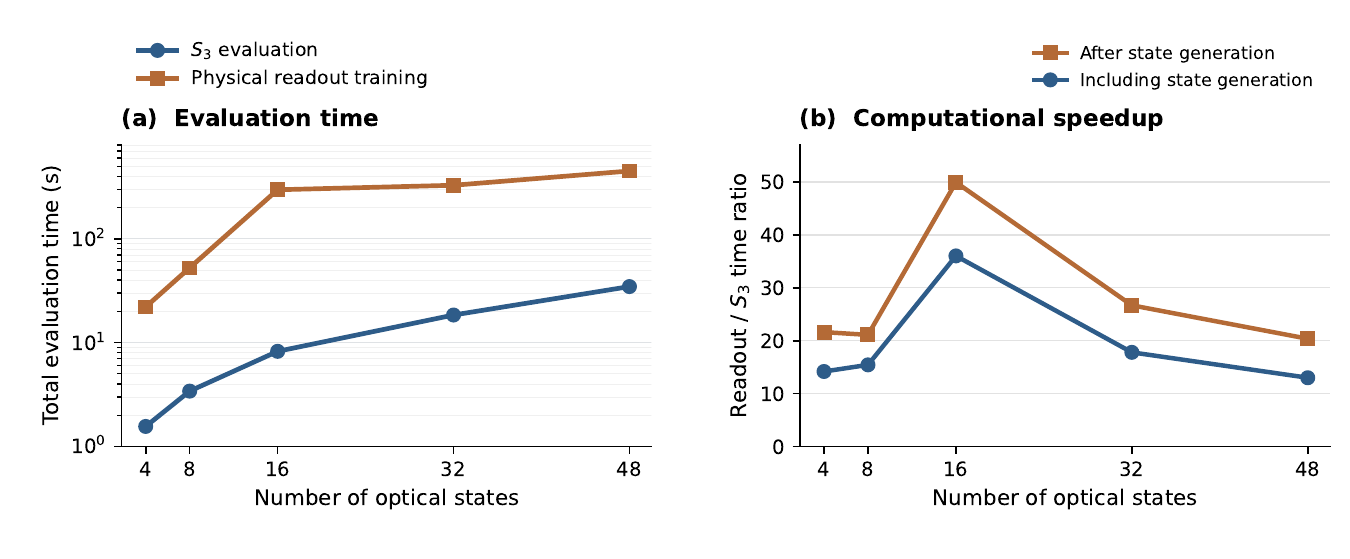}
  \caption{Computational cost of analytically evaluating $S_3$ and fitting the physically constrained optical readout. Results are for five four-port reservoir sizes, after $140$~km of fibre transmission, with $20$ temporal shifts per size. \textbf{(a)} Total recorded time over the shift grid, calculated as the sum of the respective post-state computations plus one shared optical-state-generation step per architecture. \textbf{(b)} Ratio of readout-training time to $S_3$-evaluation time, calculated either from post-state computation alone or from the complete time in (a).}
  \label{fig:runtime_benchmark}
\end{figure}

Figure~\ref{fig:runtime_benchmark}(a) compares the cumulative evaluation time over the $20$ shifts, including a single optical-state-generation step per architecture. For eight optical states, the complete sweep requires $3.41$~s with $S_3$, versus $52.57$~s when the constrained readout is fitted at every shift. At $48$ states, the corresponding times are $34.66$ and $450.13$~s. The analytical method thus reduces the measured end-to-end evaluation time by factors between $13.0$ and $36.0$ for the architectures considered [Fig.~\ref{fig:runtime_benchmark}(b)].

To distinguish the advantage of the diagnostic itself from the common cost of optical propagation, Fig.~\ref{fig:runtime_benchmark}(b) also reports the runtime ratio after optical-state generation. Summed over the same $20$ shifts, this post-state reduction ranges from $20.4$ to $50.0$ times. These ratios are not identical to the full evaluation speedups because the optical transfer response and state sequence must be computed for both procedures; this shared cost is amortised as more timing shifts are screened.

\FloatBarrier

\section{Conclusion}
\label{sec:conclusion}

We introduced a supervised but non-iterative diagnostic for evaluating coherent photonic equalisers without optimising the physical optical readout. The score $S_3=\lambda_R J_H C_{R1}$ combines normalised symbol-class contrast, target accessibility through unrestricted Hermitian quadratic features and the dominant-mode concentration of the fitted operator. This explicitly links task-dependent optical-state representations to our specific implementation of square-law detection.

Across 22\,950 four-port configuration--shift pairs, the score is strongly associated with trained-readout MSE ($\rho_{\mathrm S}=0.9718$); the relationship persists in internal-delay and nonrecurrent tapped-delay-line sweeps. Using $S_3$ for structural design yields configurations that remain effective across ten unseen internal-phase realisations after readout refitting. Relative to a uniform-delay reference, the best equalisation design reduces mean evaluation MSE by $33.5\%$ and mean input-to-detector optical loss by $18.44$~dB. For a 20-shift screening benchmark, score evaluation is 13--36 times faster than repeated constrained-readout training, including shared state generation.

These findings support task-specific analytical screening as a useful complement to direct readout-based optimisation. They establish empirical association and a demonstrated design workflow, rather than an exact error bound or universal architecture-independent predictor.

\section{Funding}
This work was supported by the European Commission in the Horizon 2020 programme under the project Nebula (871658), in the Horizon Europe programme under the projects Prometheus (101070195), POSTDIGITAL+ (101169118), Neho (101046329), Neuropuls (101070238), NEHIL (101194363) and RESPITE (101098717), and by the Belgian FWO and EOS programmes.

\section{Disclosures}
The authors declare no conflicts of interest.
\section{Data availability statement}
Data underlying the results presented in this paper are not publicly available at this time but may be obtained from the authors upon reasonable request.

\bibliography{references2}

\end{document}